\pdfoutput=1
\documentclass{article}

\usepackage{amsmath}
\usepackage{microtype}
\usepackage{graphicx}
\usepackage{booktabs}
\usepackage{enumitem} 
\usepackage{etoolbox} 
\usepackage[hypertexnames=false]{hyperref}
\makeatletter
\g@addto@macro\UrlBreaks{\do\a\do\b\do\c\do\d\do\e\do\f
  \do\0\do\1\do\2\do\3\do\4\do\5\do\6\do\7\do\8\do\9}
\makeatother

\usepackage[accepted]{mlsys2025}
\makeatletter
\renewcommand{\Notice@String}{Preprint.}
\renewcommand{\printAffiliationsAndNotice}[1]{%
  \stepcounter{@affiliationcounter}%
  {\let\thefootnote\relax\footnotetext{\hspace*{-\footnotesep}#1%
  \forloop{@affilnum}{1}{\value{@affilnum} < \value{@affiliationcounter}}{%
    \textsuperscript{\arabic{@affilnum}}\csname @affilname\the@affilnum\endcsname%
  }.\par\vspace{0.4\baselineskip}\Notice@String}}%
}
\makeatother
\hypersetup{pdfsubject={}}

\IfFileExists{pcrr7t.tfm}{}{}

\graphicspath{{figures/}}

\makeatletter
\AtBeginDocument{\setlength{\parskip}{6pt plus 1.5pt}}
\AtBeginDocument{\pretocmd{\caption}{\ifhmode\unskip\fi}{}{}}
\makeatother

\newcommand{\ourmethod}{Dovetail}
\mlsystitlerunning{FP4 KV Cache for LLM Serving on FP8-Capable GPUs}

\begin{document}

\twocolumn[
\mlsystitle{\ourmethod{}: Enabling FP4 KV Cache for Efficient\\ LLM Serving on FP8-Capable GPUs}

\mlsyssetsymbol{equal}{*}
\mlsyssetsymbol{corr}{$\dagger$}

\begin{mlsysauthorlist}
\mlsysauthor{Chengxi Liao}{equal,hkustgz}
\mlsysauthor{Yilin Liu}{equal,hkustgz}
\mlsysauthor{Ruijia Yang}{hkustgz}
\mlsysauthor{Zeyi Wen}{corr,hkustgz}
\end{mlsysauthorlist}
\begin{center}
\vskip -0.06in
\small\texttt{\{cliao118, yliu859, ryang379\}@connect.hkust-gz.edu.cn},\quad\texttt{wenzeyi@hkust-gz.edu.cn}
\end{center}

\mlsysaffiliation{hkustgz}{The Hong Kong University of Science and Technology (Guangzhou)}
\mlsyskeywords{Machine Learning, Systems}

\vskip 0.25in

\begin{abstract}
KV-cache quantization reduces the memory footprint of LLM serving, but four-bit compression alone does not guarantee faster execution, as dequantization overhead can offset the benefits of reduced memory traffic.
We present \ourmethod{}, a representation--kernel--runtime co-design that enables efficient FP8 attention with persistent FP4 KV storage. By combining accuracy-preserving Key transformations with hardware-aligned quantization and fused attention kernels, \ourmethod{} bridges the gap between low-bit compression and efficient matrix execution. Its runtime supports decode and append attention over a unified compressed KV cache.
On H100, \ourmethod{} achieves peak decode-attention speedups of 1.69$\times$ over FlashAttention-3 with FP8 KV and 2.02$\times$ over the fastest prior 4-bit kernel. Across five models from 7B to 70B, serving concurrency and decode-step throughput reach up to 1.91$\times$ and 1.77$\times$ those of FP8 KV, respectively, while maintaining model quality competitive with BF16 KV.
\end{abstract}
]

\printAffiliationsAndNotice{\textsuperscript{*}Equal contribution. \textsuperscript{$\dagger$}Corresponding author. }

\section{Introduction}
\label{sec:introduction}

Long-context large language model (LLM) serving is increasingly limited by the key--value (KV) cache. Unlike model weights, the KV cache grows with sequence length and the number of concurrent requests. The cache therefore bounds how many requests fit on a GPU, and since every decode step reads it in full, it also sets attention's memory traffic. Reducing KV precision eases both pressures.

Eight-bit KV is the current practical operating point: serving engines support FP8 KV caches \citep{vllm2026quantizedkv}, and FlashAttention-3 runs attention on FP8 Tensor Cores \citep{shah2024flashattention3}. Four bits would halve the cache again, and FP8 matrix units are a natural place to compute on it, for two reasons. First, they keep the other attention operands precise: FP4 attention kernels quantize Queries and softmax probabilities to four bits along with the cache \citep{zhang2025sageattention3}, whereas FP8 matrix units hold them at eight bits. Second, FP8 matrix units are available across widely deployed GPU generations, whereas FP4 matrix units exist only on the newest architectures \citep{zhang2025sageattention3,du2026bitdecoding,chakrabarti2026ultraquant}.

Existing four-bit KV kernels, however, do not turn the smaller cache into faster attention. They dequantize the packed codes into 16-bit operands, or into INT8 ones in TurboAttention, before matrix multiplication, unpacking, scaling, and converting every element, and this work offsets the reduced memory traffic \citep{lin2025qserve,du2026bitdecoding,kang2025turboattention}. With equal KV memory on H100, SAW-INT4, KIVI, and Kitty fit $3.6$--$5.9\times$ larger batches than FlashAttention-3 with FP16 KV, yet reach only $0.29$--$1.07\times$ its attention throughput, while FP8 KV reaches $1.91\times$.

Existing work has two further limitations. First, accuracy and execution pull in opposite directions. Layouts that preserve four-bit accuracy, such as per-channel Key scales \citep{liu2024kivi}, rotations \citep{ashkboos2024quarot,zandieh2025turboquant}, and mixed precision \citep{liao2026chanmix}, complicate the matrix multiplication with extra scales, transformations, or formats, whereas the simple block scale that low-precision matrix units can apply afterward is dominated by outlier Key channels and loses accuracy. Second, existing low-bit kernels target decode: cached-prefix append, which processes many new tokens against the stored history, is either unsupported or served by dequantizing that history to 16 bits \citep{liu2024kivi,xia2025kitty,du2026bitdecoding,jia2026sawint4}. Efficient four-bit serving thus needs a KV representation that FP8 Tensor Cores consume directly, that stays accurate under block scales, and that serves both decode and append from one persistent cache.

We present \ourmethod{}, a representation--kernel--runtime co-design that enables efficient FP8 attention with persistent FP4 KV storage on FP8-capable GPUs. Its central insight is to \emph{align the persistent KV representation with the low-precision matrix execution path}: KV is stored as FP4 codes that widen exactly into FP8 Tensor Core operands, and quantization scales are applied where the two matrix multiplications admit them, so attention never reconstructs high-precision KV tiles. This is a design rule rather than an H100-specific kernel: it needs only FP8 matrix units, and on Blackwell, whose Tensor Cores accept mixed FP4 and FP8 operands, the same FP4 pages can in principle be consumed without widening. \ourmethod{} has three components:

\begin{itemize}[label=\tiny$\bullet$, leftmargin=*, itemsep=2pt, topsep=2pt, parsep=0pt]
    \item \textbf{FP4 storage, FP8 execution.} KV is stored as packed E2M1 codes that widen exactly into E4M3 operands; Key scales are applied to the scores after $QK^\top$, and Value scales are folded into the FP8 probabilities and the online-softmax state. Decode and append kernels thus run both products on FP8 Tensor Cores without dequantizing KV.

    \item \textbf{Execution-aligned quantization.} Fixed post-RoPE Key centering and reciprocal Query--Key channel scaling, calibrated offline to minimize attention-output error, recover four-bit Key accuracy while keeping the symmetric block format that the FP8 kernels consume.

    \item \textbf{Paged serving for decode and append.} Decode and append share one FP4 page layout. The runtime integrates it with vLLM's block tables and scheduler and adds a cache-manager policy for retaining FP16 KV during chunked prefill and preemption replay.
\end{itemize}

We evaluate \ourmethod{} on H100 GPUs with kernel microbenchmarks, end-to-end serving in vLLM, and quality benchmarks. Its decode kernel is $1.39$--$1.69\times$ faster than FlashAttention-3 with FP8 KV and $1.15$--$2.02\times$ faster than the fastest prior four-bit kernel at every evaluated setting. Across five models from 7B to 70B, it serves $1.64$--$1.91\times$ the concurrent requests of FP8 KV and achieves $1.25$--$1.77\times$ its decode-step throughput at each method's memory-limited concurrency under the 16K-in/512-out workload. On Qwen3-8B and Qwen3-32B, its quality is competitive with BF16 KV across reasoning, coding, and long-context benchmarks.

\section{Background}
\label{sec:background}

\subsection{KV-Cached Attention}
\label{sec:background:attention}

For head dimension $D$, attention computes
\begin{equation}
    S=\frac{QK^\top}{\sqrt D},
    \qquad
    P=\operatorname{softmax}(S),
    \qquad
    O=PV,
    \label{eq:background-attention}
\end{equation}
where softmax applies a causal or padding mask.

During LLM inference, Keys and Values from previous tokens are stored in a
KV cache and reused by later attention operations. In the \emph{prefill}
stage, the prompt is processed and its K/V states are inserted into the
cache. During autoregressive \emph{decode}, one new token is processed at
each step and its K/V states are appended to the existing cache.

Serving systems may also process multiple new tokens against an already
cached prefix, which we refer to as \emph{cached-prefix append}
\citep{zheng2024sglang,ye2025flashinfer}; we call the attention it performs
\emph{append attention}. Modern LLMs commonly use
grouped-query attention (GQA), where multiple Query heads share one KV head.

\subsection{Low-Bit Quantization}
\label{sec:background:quantization}

Quantization maps high-precision values to a finite set of
low-precision representations. Given a codebook $\mathcal{C}$,
a scale $s$, and a zero-point $z$, quantization and
reconstruction can be expressed as
\begin{equation}
q = \operatorname{round}_{\mathcal{C}}
    \left(\frac{x}{s}+z\right),
\qquad
\hat{x} = s(q-z),
\label{eq:quantization}
\end{equation}
where $\operatorname{round}_{\mathcal{C}}$ maps a value to
its nearest representable codebook element. The codebook
may consist of uniformly spaced integers or nonuniform
floating-point values, such as E2M1 FP4. Symmetric
quantization uses a zero-centered codebook with $z=0$,
whereas asymmetric integer quantization introduces a
zero-point offset that requires additional correction
during computation.

Quantization parameters may be shared per tensor, token,
channel, or block. Finer granularity improves accuracy at
the cost of more metadata and scale handling.

\section{Design Challenges}
\label{sec:motivation}

Reducing KV storage to four bits is a co-design problem rather than a
compression problem alone. The persistent representation must remain
numerically suitable for attention, map efficiently to GPU matrix
execution, and remain usable as KV state grows inside a serving runtime.
These objectives are tightly coupled: additional numerical flexibility can
complicate execution, while a highly regular representation can impose
stronger quantization constraints.

\subsection{From KV Compression to Kernel Efficiency}
\label{sec:motivation:execution}

Reducing KV storage does not necessarily accelerate attention.
A smaller cache reduces memory traffic and admits larger batches, but
attention throughput also depends on how compressed values are consumed
by Tensor Cores. Before cached K/V participates in $QK^\top$ or $PV$,
the stored representation must be mapped into operands accepted by the
matrix engine, which may involve bit unpacking, scale handling,
numerical reconstruction, format conversion, and layout preparation.
On modern GPUs, Tensor Cores provide high throughput for supported matrix
operations, so this non-MMA preparation can occupy a significant share
of attention execution and offset the savings in KV traffic
\citep{lin2025qserve,du2026bitdecoding,kang2025turboattention}.

\begin{figure}[t]
  \centering
  \includegraphics[width=\columnwidth]{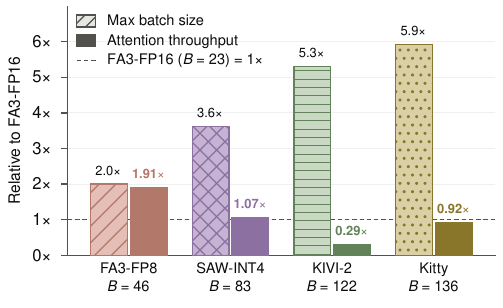}
  \caption{Maximum batch and throughput at equal KV memory:
  Qwen3-8B decode on one H100, 16,896 tokens per request.}
  \label{fig:motivation:execution-results}
\end{figure}

Figure~\ref{fig:motivation:execution-results} illustrates this gap
under the same KV memory. FlashAttention-3 FP8 fits a $2.0\times$
larger batch than FlashAttention-3 FP16 and reaches $1.91\times$ its
attention throughput. SAW-INT4~\citep{jia2026sawint4},
KIVI~\citep{liu2024kivi}, and Kitty~\citep{xia2025kitty} fit
$3.6\times$, $5.3\times$, and $5.9\times$ larger batches, yet reach
only $1.07\times$, $0.29\times$, and $0.92\times$ of FP16 throughput. Translating higher
compression into higher throughput requires co-designing the compressed
representation with the attention kernel.

\begin{figure}[t]
  \centering
  \includegraphics[width=\columnwidth]{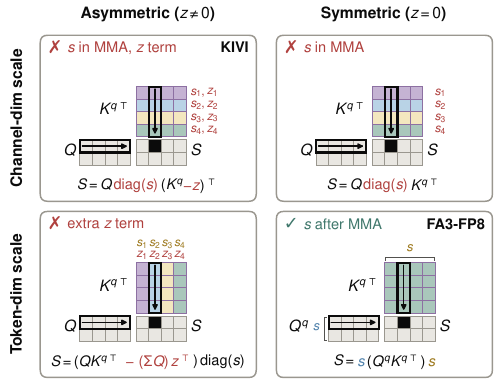}
  \caption{One QK MMA tile under four Key quantization layouts,
  reducing over channels. $K^q$ holds the low-bit Key codes, $s$ the scales
  and $z$ the zero points; $\Sigma Q$ is the row sum of $Q$.}
  \label{fig:motivation:scale-path}
\end{figure}

A central consideration in such co-design is where quantization scales
sit relative to the MMA reduction dimension. KIVI, for example,
quantizes Keys per channel and Values per token to preserve numerical
fidelity. For $QK^\top$, the reduction runs over
Key channels. As Figure~\ref{fig:motivation:scale-path} shows,
channel-wise Key scales vary within each dot product and cannot be
applied after the MMA; they must be incorporated into the operands or
handled through scale-aware accumulation, and a zero point adds a
correction term to every output. Only a symmetric scale shared across
the reduction dimension of an MMA tile, as in FlashAttention-3 FP8,
allows the quantized dot product to be rescaled after the MMA.

For $PV$, the reduction instead runs over cached tokens, so the
favorable and unfavorable scale layouts reverse. Token-varying Value
scales, as in KIVI, vary within each dot product and must be accounted
for within the multiplication or accumulation; asymmetric zero points
impose an analogous correction. Value scales shared across the reduced
tokens of a tile permit post-MMA rescaling. The kernel-side challenge
is therefore to align scale granularity and zero-point handling with
both $QK^\top$ and $PV$, enabling low-precision MMA without costly
high-precision KV reconstruction. These constraints, however, restrict quantization flexibility and
raise the accuracy challenge below.

\subsection{Accuracy--Execution Tradeoff at Four Bits}
\label{sec:motivation:accuracy}

\begin{figure}[t]
  \centering
  \includegraphics[width=\columnwidth]{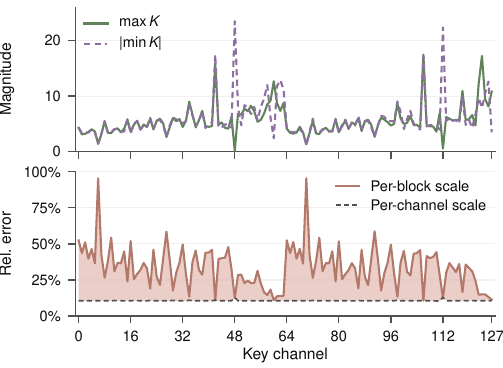}
  \caption{Key range (top) and FP4 error (bottom) per channel under
  symmetric per-block and per-channel scales over 64 tokens. Qwen3-8B,
  layer 14, KV head 4.}
  \label{fig:motivation:accuracy}
\end{figure}

At four bits, a symmetric scale shared across the reduction dimension
is costly: the largest elements of a block set its scale and leave few
representable values for the rest.
Post-RoPE Keys expose this cost directly.
The top panel of Figure~\ref{fig:motivation:accuracy} shows that their
dynamic range varies widely across channels, consistent with prior
observations \citep{liu2024kivi,lin2025qserve}: a few outlier
channels, such as 48 and 112, reach about four times the magnitude of
a typical channel. These channels are also offset rather than
symmetric, with almost all of their values negative. Because a block
scale is shared along the channel dimension, these outliers set it for
every channel in the block. The bottom panel shows the cost. With one
scale per channel over 64 tokens, every channel has a relative error
near 11\%. Under the shared block scale, only the outlier channels
retain this accuracy; the error of the median channel rises to 34\%,
and the smallest channels lose almost all of their values. Across all
288 KV heads of Qwen3-8B, the median channel's error under the shared
scale is 30\%.

The remedies that fit this distribution are the layouts that
Section~\ref{sec:motivation:execution} rules out. Per-channel scales
\citep{liu2024kivi} would reach the 11\% error but vary within each
$QK^\top$ dot product, and zero points that absorb the offset of
channels such as 48 and 112 add a correction term to every output
(Figure~\ref{fig:motivation:scale-path}). Other adaptations, such as
rotations \citep{ashkboos2024quarot} and channel-aware mixed precision
\citep{liao2026chanmix}, improve fidelity but add operand
transformations or additional formats to attention execution. The
resulting question is:
\emph{how can an execution-aligned FP4 block format preserve
numerical fidelity without adding scale domains or zero-point corrections to the MMA
reduction?}

\subsection{Decode and Append in LLM Serving}
\label{sec:motivation:serving}

In a serving engine, the KV cache is persistent state: entries are
appended as requests progress, and the stored history is read again
by every later attention call of the request
\citep{kwon2023pagedattention,zheng2024sglang}. These reads take two
forms. Autoregressive decode processes one new token per request.
Cached-prefix append processes many new tokens of a request against
its stored history \citep{zheng2024sglang,ye2025flashinfer}; it
arises during chunked prefill, multi-turn continuation, or
recomputation of a preempted request.
A compressed history must therefore serve both.

The two forms stress different resources. Decode uses each cached
token in only a few dot products, one per Query head of its GQA
group, so it is memory bound and gains directly from a four-bit read.
Append reuses each KV tile across many Query tokens; it is compute
bound, so reading fewer bytes saves little and its speed is set by
Tensor Core throughput. Existing low-bit KV kernels, however, target
decode: they either support only single-token queries or handle
append by dequantizing the history to FP16
\citep{liu2024kivi,xia2025kitty,du2026bitdecoding,jia2026sawint4}.
The serving
challenge is therefore to consume one persistent compressed history
efficiently in both regimes: saving memory traffic in decode while
sustaining Tensor Core throughput in append, without re-encoding or
reconstructing the history.

\begin{figure*}[t]
  \centering
  \includegraphics[width=\textwidth]{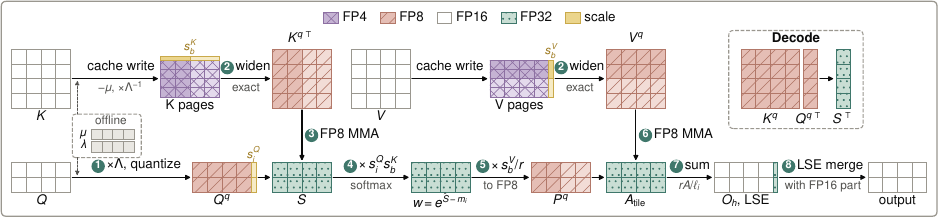}
  \caption{\ourmethod{} from the cache write to the attention
  output. Steps are numbered in the order of the append kernel; the two
  shades mark blocks $b$ and $b{+}1$ of one tile.}
  \label{fig:design:dataflow}
\end{figure*}

\section{\ourmethod{} Design}
\label{sec:design-overview}

\ourmethod{} is a representation--kernel--runtime co-design for FP8
attention over a persistent FP4 KV cache. Its central principle is to
separate code widening from numerical scale restoration. Packed FP4 codes
are widened exactly into FP8 matrix operands, and no scale is applied to
individual KV elements before MMA. Instead, each scale is moved to where it
is constant along the reduction or attached to an operand the kernel
produces anyway: Query and Key scales multiply the scores after $QK^\top$,
Value scales are folded into the probability operand of $PV$, and
channel-wise Key factors are folded into the Query. Compressed KV is thus
consumed by FP8 Tensor Cores without reconstructing high-precision KV tiles;
Figure~\ref{fig:design:dataflow} traces this dataflow from the cache write
to the attention output.

Section~\ref{sec:lowbit-attention} describes the FP4 representation and
the scale-folded attention kernels that address the execution challenge of
Section~\ref{sec:motivation:execution}. Section~\ref{sec:design} recovers
the accuracy lost to shared block scales
(Section~\ref{sec:motivation:accuracy}) through fixed Query--Key
transformations that keep the same representation.
Section~\ref{sec:serving-runtime} integrates the compressed history into
paged serving, where one persistent cache serves both decode and append
(Section~\ref{sec:motivation:serving}).

\subsection{FP8 Attention over an FP4 KV Cache}
\label{sec:lowbit-attention}

\paragraph{Execution-aligned representation.}
\label{sec:kernel:representation}
The cache write stores Keys and Values as packed E2M1 FP4 pages with one
symmetric FP16 scale per block. A block spans 64 consecutive tokens of one
KV head across all channels; it is one cache page, so its scale is fixed
once the page is written and the history is never re-encoded. The block shape follows the reductions of attention:
a Key scale is constant along the channel reduction of $QK^\top$, a Value
scale along each block of the token reduction of $PV$, and symmetric
scales add no zero-point terms to either product. At attention time, the
kernel quantizes Queries per row to E4M3FN
(Figure~\ref{fig:design:dataflow}, step~1) and widens the FP4 pages into
FP8 operands (step~2). Widening is exact, because E4M3FN represents all
eight E2M1 magnitudes $\{0,0.5,1,1.5,2,3,4,6\}$, and it applies no scale,
so no scaled FP16 KV tile is materialized and both products run as FP8 MMA
(steps~3 and~6). Widening is cheap integer work because codes pack along each product's
reduction dimension (Section~\ref{sec:eval:breakdown}).

\paragraph{Scale folding.}
\label{sec:kernel:scales}
\label{sec:design:granularity}
\label{sec:kernel:softmax}
\label{sec:kernel:pv}
Each scale is applied where it is constant along a reduction. Both scales
of $QK^\top$ are, so they multiply the scores (step~4): with $b(j)$ the block of token $j$,
\begin{equation}
  \widehat S_{ij}
  = \frac{s_i^Q s_{b(j)}^K}{\sqrt D}
    \langle Q_i^q,K_j^q\rangle,
  \label{eq:head-wide-score}
\end{equation}
and the scale product joins the multiplier that online softmax already
applies to the scores. Each block of a tile receives its own factor before
the running maximum $m_i$ is taken. $PV$ instead reduces over tokens, and
$s^V_b$ changes at every block boundary inside the reduction, so restoring
it after the MMA would need one accumulator or one output rescaling per
block. \ourmethod{} instead folds it into the only $PV$ operand the kernel
produces, the probabilities, as they are rounded to FP8 (step~5):
\begin{equation}
  P^q_{ij}
  = \operatorname{round}_8
    \left(c\,w_{ij}\frac{s_{b(j)}^V}{r}\right),
  \label{eq:folded-probability-operand}
\end{equation}
where $w_{ij}$ is the unnormalized softmax weight relative to $m_i$,
$c=16$ is a fixed multiplier and $r$ is a reference Value scale. Carrying the
ratio $s^V_b/r$ instead of $s^V_b$ keeps $P^q$ within the E4M3FN range. Each tile's
$PV$ MMA starts with a zeroed FP32 accumulator $A_{\mathrm{tile}}$
(step~6). The kernel updates $r$ only when a block's scale moves far
from it. It rescales the running numerator $A$ when $r$ or $m_i$ changes,
then adds $A_{\mathrm{tile}}$ in FP32. The tile reset
limits the effect of Tensor Core accumulation precision to one tile.
Each block's row sum is multiplied by $r/s^V_b$ before it enters the
normalizer $\ell_i$. After the last tile, $rA/\ell_i$ gives the
normalized history output $O_h$, and the kernel exports its LSE
(step~7).

\paragraph{Tensor Core mapping.}
\label{sec:kernel:mapping}
FP8 WGMMA requires both shared-memory operands to be contiguous along the
reduction and, unlike FP16, cannot transpose an operand on load. Each page
is therefore laid out for its product, Keys with channels contiguous along
token rows and Values with tokens contiguous along channel rows, and is
widened directly into the operand that Figure~\ref{fig:design:dataflow}
draws above each product, so no KV tile is transposed. Pages are
also head-major: each (page, KV head) pair is one contiguous 4\,KB block
at head dimension 128, staged by one asynchronous copy, whereas the FP16
paged cache interleaves all KV heads within each token. Append places Query rows along WGMMA's M dimension, 64 per warpgroup; the
warpgroups of a thread block share each widened KV tile, and $P^q$ passes
from registers directly to the PV MMA. Decode has too few Query rows to
fill M, so it evaluates the transposed products $S^\top=KQ^\top$ and
$O^\top=V^\top P^\top$, with the KV tile along M and the GQA group, padded
to 8, along N (inset). Transposing a product swaps its operands but not
its reduction dimension, so both mappings read the same pages. Both
kernels load the next tile asynchronously while the current one computes.
Append also widens it there, on a producer warpgroup, while decode widens
each tile just before its MMAs; decode is memory-bound, so widening hides under the page stream. Both kernels split long histories across
thread blocks whose partial outputs merge by LSE.

\subsection{Accuracy-Preserving Quantization}
\label{sec:design}

The block scales of Section~\ref{sec:lowbit-attention} are shared across
channels, so at four bits the few outlier Key channels of
Section~\ref{sec:motivation:accuracy} set the scale for every other channel
and leave it few codes. \ourmethod{} therefore smooths the Keys before
quantization with two fixed per-channel transformations, calibrated offline per KV head by Algorithm~\ref{alg:output-calibration}
(Figure~\ref{fig:design:dataflow}, offline box).

\begin{algorithm}[t]
  \caption{Offline calibration of one KV head.}
  \label{alg:output-calibration}
  \linespread{1.15}\selectfont
  \begin{algorithmic}[1]
    \REQUIRE post-RoPE $Q,K,V$ of a calibration set
    \STATE $\mu\gets\operatorname{mean}(K)$, \ $K\gets K-\mu$
    \STATE $a\gets\operatorname{P}_{99}(|K|)$
    \STATE $O\gets\operatorname{Attn}(Q,K,V)$
    \FOR{$\alpha\in\{0,0.05,\dots,1\}$}
      \STATE $\Lambda\gets\operatorname{diag}(a^\alpha)$
      \STATE $\widehat Q\gets\mathcal Q_8(Q\Lambda)\Lambda^{-1}$, \
        $\widehat K\gets\mathcal Q_4(K\Lambda^{-1})\Lambda$
      \STATE $E_\alpha\gets\|\operatorname{Attn}(\widehat Q,\widehat K,V)-O\|
        /\|O\|$
    \ENDFOR
    \STATE \textbf{return} $\mu$, \ $\lambda=a^{\alpha^*}$ with
      $\alpha^*=\arg\min_\alpha E_\alpha$
  \end{algorithmic}
\end{algorithm}

\paragraph{Centering and reciprocal scaling.}
\label{sec:design:centering}
\label{sec:design:reciprocal}
We center the post-RoPE Keys by a channel mean $\mu$ and move a
per-channel factor from the Keys to the Queries:
\begin{equation}
  Q'=Q\Lambda,\qquad
  K'=(K-\mathbf 1\mu^\top)\Lambda^{-1},
  \label{eq:reciprocal-transform}
\end{equation}
with $\Lambda=\operatorname{diag}(\lambda)$ positive. As in
SageAttention~\citep{zhang2025sageattention}, centering shifts every logit
of a Query row by the same constant, which softmax ignores, and the factors
cancel in each dot product, so attention is unchanged before quantization.
The Query absorbs $\Lambda$ cheaply: FP8 keeps nearly the same relative
precision at any channel magnitude, whereas FP4 Keys share one scale per
block.
The factors are $\lambda=a^\alpha$, where $a$ is a per-channel range of the
centered Keys and $\alpha\in[0,1]$ trades error between channels: dividing
channel $c$ by $\lambda_c$ shrinks its share of the block range but
multiplies its rounding error by $\lambda_c$ once the Query undoes the
factor, and every logit weights that error by the Query's magnitude in
channel $c$. The best $\alpha$ thus depends on the Queries and the softmax,
so we select it by the attention-output error, following
AWQ~\citep{lin2024awq}. QServe scales Keys with factors shared by each
RoPE channel pair~\citep{lin2025qserve}; ours are per channel. Keys are
transformed once when their page is written, so the only runtime cost is
scaling the Queries during their quantization (step~1).

\begin{figure}[t]
  \centering
  \includegraphics[width=\columnwidth]{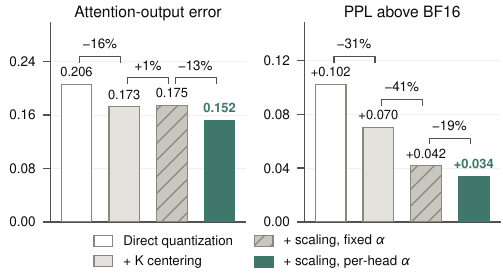}
  \caption{Attention-output error and excess perplexity as each Key
  transformation is added (Qwen3-8B, WikiText-2); brackets give each
  step's change.}
  \label{fig:design:three-method-bars}
\end{figure}

\paragraph{Output-based calibration.}
\label{sec:design:lambda-selection}
Algorithm~\ref{alg:output-calibration} runs offline per KV head on
post-RoPE activations of a calibration set.
It sets $\mu$ to the channel mean of the Keys and $a$ to the 99th-percentile
magnitude of each centered channel, then picks $\alpha$ from a grid by the relative attention-output error. Each candidate quantizes Queries
and Keys as the kernels do, $\mathcal Q_8$ to FP8 per Query row and
$\mathcal Q_4$ to FP4 per 64-token Key block, while Values stay exact, so
the error reflects only what $\lambda$ controls. Centering and calibrated
scaling together cut the attention-output error from 0.206 to 0.152 and the
excess perplexity from 0.102 to 0.034
(Figure~\ref{fig:design:three-method-bars}).

\begin{figure}[b]
  \centering
  \includegraphics[width=\columnwidth]{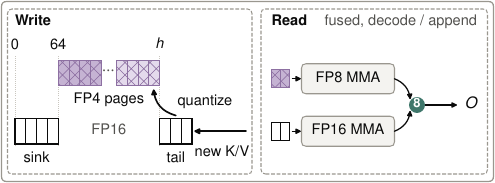}
  \caption{KV of one request on the compressed-history path. Full FP16
  tail pages are quantized to FP4; each fused kernel reads the FP4 pages
  with FP8 MMA and the FP16 tokens with FP16 MMA, then merges the two.}
  \label{fig:design:lifecycle}
\end{figure}

\subsection{Persistent Paged Serving}
\label{sec:serving-runtime}

\ourmethod{} runs as the attention backend of a paged serving engine (vLLM
in our implementation) and reuses its block tables and
scheduling~\citep{kwon2023pagedattention}, with a separate cache manager
for FP16 KV allocation and retention. On the compressed-history path,
each request keeps its history as write-once FP4 pages plus FP16 KV for
the attention sink and live tail (Figure~\ref{fig:design:lifecycle}).
Two choices let these pages persist: Keys are stored in one static form,
and decode and append read one layout.

\paragraph{Static Key form.}
\label{sec:serving-runtime:write}
The FP4 Key cache stores Keys as $(K-\mathbf 1\mu^\top)\Lambda^{-1}$
(Equation~\ref{eq:reciprocal-transform}).
Post-RoPE Keys are centered on entry, FP16 ones included, so both parts
use the same score offset. Because $\mu$ and $\Lambda$ are fixed offline,
a page's codes and scales are final once written; a running mean of the
growing sequence would drift and force written pages to be re-encoded.
The page writer scales Keys by $\Lambda^{-1}$ and packs completed pages
during prefill or before decode first reads them as FP4. The manager
releases FP16 blocks as they leave the live window. By default, the first
64 tokens stay in FP16 as an attention sink~\citep{xiao2024streamingllm},
so decode reads at most 128 FP16 tokens per layer, including the current
token.

\paragraph{One layout for decode and append.}
\label{sec:serving-runtime:read}
Each page is laid out once for the FP8 products of
Section~\ref{sec:lowbit-attention}; neither decode nor append converts,
transposes or dequantizes the history. With $N$ cached tokens, the default
boundary $h=64\lfloor N/64\rfloor$ ends the last full page.
Decode ($T=1$ new token) and cached-prefix append ($T>1$) each use a fused
kernel: it reads the FP4 pages in $[64,h)$ with FP8 MMA, reads the sink
$[0,\min(h,64))$ and the tail $[h,N{+}T)$ with FP16 MMA, and merges the two
partial outputs by their LSE (step~8). Append applies a causal mask and
zeros padded Values before $PV$. The two parts partition $[0,N{+}T)$,
and $h$ is fixed when the call starts, so a page completed by the call's
own tokens is read from FP16 this time. Decode gains from the four-bit
read and append uses FP8 MMA over the same pages.

The first prefill chunk uses FP16 FlashAttention-3. Later chunks read
either a retained FP16 prefix or FP4 history with the fused append kernel.
Admission and FP16 retention use the full prefill length, including any
generated tokens replayed after preemption.

\section{Evaluation}
\label{sec:evaluation}

\begin{figure*}[t]
\centering
\includegraphics[width=\textwidth]{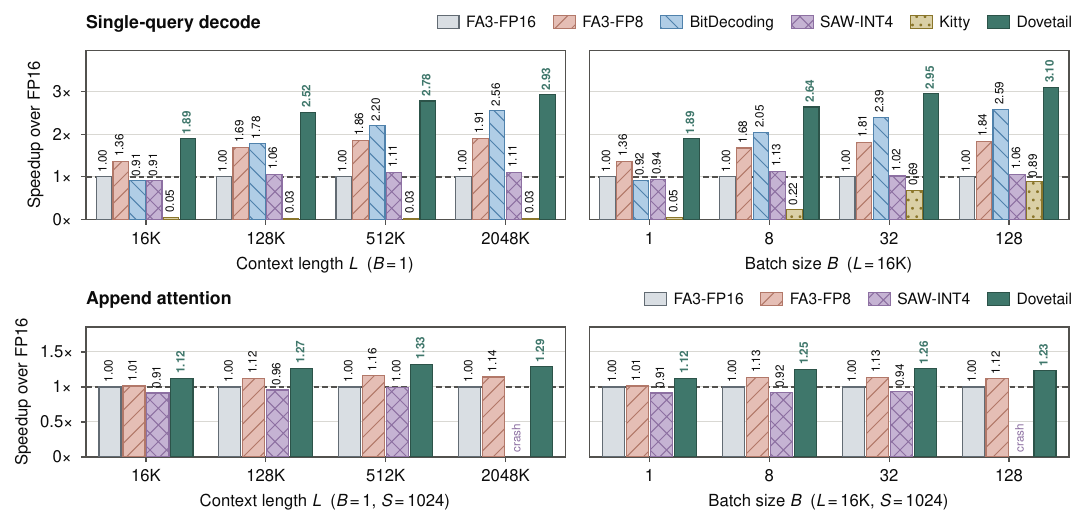}
\caption{Kernel performance: context and batch scaling on the
GQA-4 shape. Each sweep shows four of its eight measured settings; the
text quotes all eight.}
\label{fig:kernel-scaling}
\end{figure*}

\subsection{Settings}
\label{sec:eval:setup}

\paragraph{Models.}
Kernel measurements use the attention shape of Qwen3-8B (GQA). Serving experiments cover Llama-2-7B, Qwen3-8B,
Qwen3-32B, Qwen3-30B-A3B (MoE) and Llama-3.3-70B with BF16 weights.
Model quality is evaluated on Qwen3-8B and Qwen3-32B.

\paragraph{Benchmarks.}
Quality is measured with the Language Model Evaluation
Harness~\citep{gao2024lmeval} on GSM8K~\citep{cobbe2021gsm8k} (strict
match), MATH-500~\citep{hendrycks2021math,lightman2024verify},
MMLU-Pro~\citep{wang2024mmlupro} (5-shot chain of thought), GPQA
Diamond~\citep{rein2024gpqa} (avg@8), AIME 2025 (avg@16 over 30 problems,
thinking enabled with a 24K-token generation budget) and
HumanEval~\citep{chen2021humaneval} (pass@1), and at long context on
LongBench~\citep{bai2024longbench} (16 English subsets),
RULER~\citep{hsieh2024ruler} (13 subsets at 32K) and WikiText-2
perplexity~\citep{merity2017wikitext} over 4096-token windows. Sampled
metrics use temperature $0.6$.

\paragraph{Baselines.}
All experiments run on H100 80\,GB GPUs. We implement our decode and
append attention kernels in TileLang~\citep{wang2025tilelang}. End to end, \ourmethod{} is an
attention backend for vLLM and is compared with vLLM's 16-bit and FP8 KV
caches on its FlashAttention-3 backend, with the scheduler
unchanged, and with SAW-INT4~\citep{jia2026sawint4} in its own SGLang
implementation. The kernel
comparison runs the same FlashAttention-3 kernels standalone, in FP16 and
FP8, and adds three 4-bit KV kernels, BitDecoding~\citep{du2026bitdecoding},
SAW-INT4 and Kitty~\citep{xia2025kitty}; BitDecoding and Kitty have no
serving-engine integration, so they appear in kernel comparisons only.
TurboQuant~\citep{zandieh2025turboquant} is evaluated only for accuracy, as its vLLM kernels are not performance-optimized.
These formats differ from ours, but all store at most about four bits per
element, as ours does. The KV-split counts of
FlashAttention-3 and SAW-INT4 are swept per setting and the
fastest value reported, while ours come from closed-form rules without
per-setting search; each kernel point is the median of three processes.

\subsection{Kernel Performance}
\label{sec:eval:kernel}

\paragraph{Single-query decode.}
\ourmethod{} is the fastest of the six kernels at all 15 settings of the
two sweeps (Figure~\ref{fig:kernel-scaling}, top). Its advantage over FP16
grows along both axes, from $1.89\times$ at $L=16$K, $B=1$ to $2.93\times$
at $L=2048$K and $3.10\times$ at $B=128$. Over FP8 the lead is a steadier
$1.39$--$1.69\times$, since FP8 halves the same traffic that we quarter.
In the context sweep, BitDecoding starts below FP16 and gains with length,
narrowing our lead over it from $2.08\times$ to $1.15\times$ at $L=2048$K.
Across both sweeps, our lead over the fastest 4-bit baseline is
$1.15$--$2.02\times$, using the faster baseline measurement where the
sweeps overlap. SAW-INT4 stays within $0.91$--$1.13\times$ of FP16, and
Kitty never reaches it.

\paragraph{Append attention.}
With 1024 Query tokens per request the operation is compute bound
(Figure~\ref{fig:kernel-scaling}, bottom), and a four-bit read saves
less of the total time. \ourmethod{} reaches $1.12$--$1.33\times$ FP16
and $1.10$--$1.15\times$ FP8 throughput over the 15 sweep settings.
Of the 4-bit baselines only SAW-INT4 can append to a compressed history,
and it first reconstructs the history into FP16 for FlashAttention-3: it
reaches $0.91$--$1.00\times$ FP16 and faults at the two largest settings.
\ourmethod{} appends directly from FP4 pages without a
history-sized FP16 workspace (Section~\ref{sec:eval:serving}).

\begin{figure*}[t]
\centering
\includegraphics[width=\textwidth]{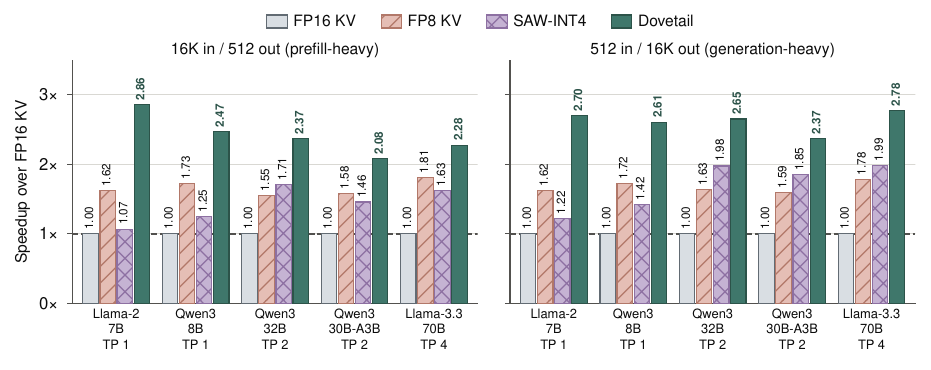}
\caption{End-to-end serving: decode-step throughput at each
method's own memory-limited concurrency $B_{\max}$. Llama-2-7B is run at
16K, beyond its native context.}
\label{fig:serving-models}
\end{figure*}

\subsection{End-to-End Serving}
\label{sec:eval:serving}

\paragraph{Setup.}
Two workloads of the same length separate the effect of prefill:
16K-token prompts with 512 generated tokens at a fixed concurrency $B$,
and the transpose, 512 in and 16K out. A request holds the same
16{,}896 tokens of KV either way. For each method, $B_{\max}$ is the
highest measured concurrency at which both workloads reach $B$ running
requests without preemption. The decode-step rate, $B$ over the median
inter-token latency, excludes prefill and is primary, reflecting disaggregated
decode performance; the end-to-end rate, output tokens over
wall-clock time, includes it.

\paragraph{Concurrency and decode throughput.}
Measured $B_{\max}$ is $3.29$--$3.82\times$ FP16 and $1.64$--$1.91\times$
FP8 across the five models. At those operating points
(Figure~\ref{fig:serving-models}) the decode-step rate is
$2.08$--$2.86\times$ FP16 and $1.25$--$1.77\times$ FP8 at 16K in and 512
out, and $2.37$--$2.78\times$ and $1.49$--$1.67\times$ at 512 in and 16K
out. \ourmethod{} is the fastest of the four caches on every model under
both workloads. SAW-INT4 holds $3.30$--$3.57\times$ FP16's concurrency,
$0.93$--$1.04\times$ ours, and its decode kernel runs at about FP16's speed
(Section~\ref{sec:eval:kernel}). Its decode-step rate reaches
$1.07$--$1.99\times$ FP16 and $0.66$--$1.21\times$ FP8, and
\ourmethod{} leads it by $1.28$--$2.68\times$.

\paragraph{End-to-end throughput.}
At 16K in and 512 out, prefill accounts for much of the wall-clock time,
and the end-to-end lead over FP8 is $1.06$--$1.40\times$. At 512 in and 16K out the
decode-step and end-to-end rates agree within $5.3\%$ across the vLLM
configurations, and \ourmethod{} leads end to end by $2.38$--$2.79\times$ FP16 and
$1.48$--$1.67\times$ FP8; on Llama-3.3-70B the lead over FP8 grows from
$1.07\times$ to $1.56\times$.

\begin{figure*}[t]
\centering
\includegraphics[width=\textwidth]{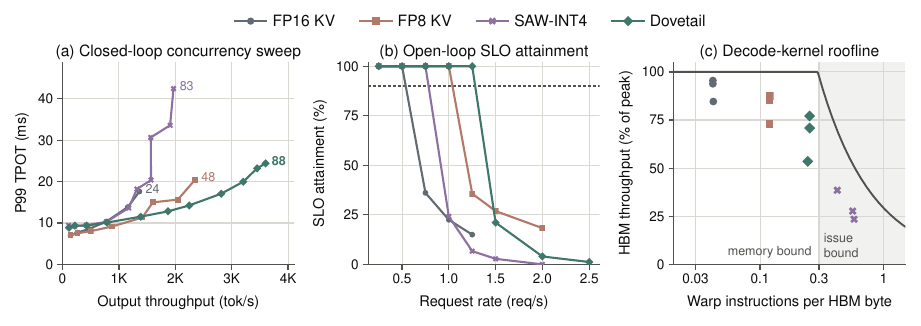}
\caption{Serving on Qwen3-8B. (a) Concurrency swept up to each method's
$B_{\max}$ at 512 in and 16K out. (b) Poisson arrivals at 8K in and 2K
out, with an SLO of TTFT $\le 2$\,s and TPOT $\le 50$\,ms. (c) Decode
kernels on one H100 by warp instructions per HBM byte; the roof is the
issue rate over the HBM bandwidth.}
\label{fig:serving-tradeoff}
\label{fig:roofline}
\end{figure*}

\paragraph{Latency--throughput tradeoff.}
Figure~\ref{fig:serving-tradeoff}a sweeps the concurrency on Qwen3-8B at 512
in and 16K out. At FP16's measured ceiling of $B=24$, \ourmethod{}
delivers $1.37\times$ FP16's and $1.17\times$ FP8's end-to-end
throughput at a P99 TPOT of $12.8$\,ms against $17.6$ and $15.0$\,ms. At
each method's own measured ceiling (24, 48 and 88) \ourmethod{} reaches
$2.64\times$ FP16 and $1.53\times$ FP8.
SAW-INT4 tracks FP16 up to $B=24$ and peaks at $B=83$ with $0.84\times$
FP8's peak throughput, at a P99 TPOT of $42.5$\,ms against our
$24.4$\,ms at $B=88$.

\paragraph{Under load.}
Under Poisson arrivals (Figure~\ref{fig:serving-tradeoff}b) \ourmethod{}
keeps at least $90\%$ of requests within the SLO up to 1.25 requests per second,
against 1.0 for FP8, 0.75 for SAW-INT4 and 0.5 for FP16. At each method's
first load below that target, median TTFT exceeds its limit for FP16 and FP8, and
median TPOT does so for the 4-bit caches. A single 128K-token prompt
prefilled in 8K-token chunks reaches its first token in $12.46$\,s,
against $12.08$\,s for FP16 on the same GPU. Peak device memory is the
same at 32K, 64K and 128K tokens.

\subsection{Execution Analysis}
\label{sec:eval:breakdown}

\begin{figure}[t]
\centering
\includegraphics[width=0.87\columnwidth]{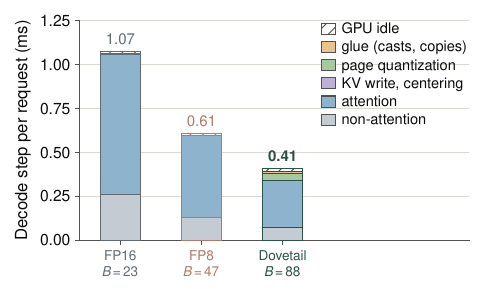}
\caption{Per-request breakdown of a Qwen3-8B decode step at 16.4K context
at or just below each method's serving ceiling.}
\label{fig:breakdown}
\end{figure}

\paragraph{Setup.}
Decode kernels are captured with Nsight Compute at three points of
Section~\ref{sec:eval:kernel} ($B=1$, $L=128$K; $B=32$ and $128$,
$L=16$K) at the same split counts, summing all kernels of one call.
The FP16, FP8 and \ourmethod{} servers of Section~\ref{sec:eval:serving}
are traced with vLLM's torch profiler over one 16K-token prefill and 100
decode steps of one wave of 16K-token requests at or just below each
method's serving ceiling. \emph{Idle} is step wall time minus GPU-busy time.

\paragraph{The instruction budget of a four-bit cache.}
An H100 issues about $0.29$ warp instructions in the time its HBM delivers
one byte. A decode kernel that reads a four-bit cache therefore has about
$4.7$ thread instructions per KV element to stream at peak, against $9$
for FP8 and $19$ for FP16, and everything it does per element---widening,
scaling, its share of the softmax, address arithmetic---must fit in that
budget. Figure~\ref{fig:roofline}c places the FlashAttention-3, SAW-INT4 and \ourmethod{} kernels against it.
FlashAttention-3 issues $0.04$ (FP16) and $0.12$ (FP8) warp instructions
per byte and streams at $73$--$96\%$ of peak. \ourmethod{} issues
$0.24$--$0.25$, half of it widening,
and still streams at $71$--$77\%$ for
$B\ge32$; at $B=1$ it reaches $54\%$, with the merge of the split history
taking $15\%$ of the call. SAW-INT4, which dequantizes every element with
an FP32 scale and zero point, issues $0.42$--$0.58$, $1.4$--$2.0$ times
the budget, and streams at $23$--$39\%$. BitDecoding, the strongest 4-bit
baseline of Section~\ref{sec:eval:kernel}, is limited by register
pressure instead: its main kernel holds $242$ registers per thread, which
caps it at two thread blocks and $11$--$12\%$ of the warp slots per SM,
too few warps to hide HBM latency, and it streams at $40$--$71\%$ of peak.
Because \ourmethod{}'s
widening applies no scale, and each scale is applied once per score or per
probability rather than once per element
(Section~\ref{sec:lowbit-attention}), the four-bit read fits the budget
in a 64-register kernel with $35.4\%$ achieved occupancy at $B=32$.

\paragraph{From decode to append.}
Timed at $B=8$, $L=32$K with more Query tokens per request, throughput
relative to FP8 moves from $1.56\times$ at decode to $1.10$--$1.13\times$
once 64 or more Query rows share a KV head and the append kernel takes
over. At 1024 Query tokens, code widening is $23.6\%$ of its issued
instructions in a kernel whose issue slots are $53.6\%$ busy.

\begin{table*}[t]
\centering
\small
\setlength{\tabcolsep}{2pt}
\caption{Model quality with BF16, FP8 and \ourmethod{}'s FP4 KV cache,
 and on Qwen3-8B with the TurboQuant and SAW-INT4 4-bit caches
 (benchmarks in Section~\ref{sec:eval:setup}). All entries except
 perplexity are percentages, and higher is better. AIME25 is avg@16.}
\label{tab:accuracy}
\vskip 0.15in
\begin{tabular*}{\textwidth}{@{\extracolsep{\fill}}llccccccccc}
\toprule
Model & Method & GSM8K & MATH-500 & MMLU-Pro & GPQA & AIME25 & HumanEval & LongBench & RULER & Perplexity~$\downarrow$ \\
\midrule
Qwen3-8B & BF16-KV & 87.57 & 80.80 & 61.93 & 56.57 & 61.67 & 83.54 & 36.33 & 89.62 & 9.002 \\
 & FP8-KV & 87.11 & 82.20 & 61.97 & 54.67 & 59.58 & 84.76 & 36.00 & 89.55 & 9.000 \\
 & TurboQuant & 85.29 & 79.80 & 61.34 & 56.44 & 60.21 & 85.37 & 35.80 & 88.79 & 9.258 \\
 & SAW-INT4 & 86.73 & 79.80 & 60.41 & 55.62 & 61.88 & 80.49 & 35.40 & 88.82 & 9.033 \\
 & \ourmethod{} & 87.19 & 83.00 & 60.80 & 55.11 & 61.88 & 85.37 & 35.85 & 88.33 & 9.032 \\
\midrule
Qwen3-32B & BF16-KV & 72.40 & 87.40 & 70.51 & 64.96 & 71.46 & 89.02 & 30.92 & 92.40 & 7.016 \\
 & FP8-KV & 72.18 & 85.60 & 70.20 & 62.75 & 70.00 & 90.85 & 31.32 & 92.71 & 7.061 \\
 & \ourmethod{} & 72.40 & 86.40 & 70.00 & 63.70 & 68.75 & 90.24 & 31.07 & 91.25 & 7.093 \\
\bottomrule
\end{tabular*}

\end{table*}

\paragraph{In the serving step.}
At the profiled batches (Figure~\ref{fig:breakdown}), attention dominates
the decode step and costs $0.80$, $0.46$ and $0.27$\,ms per request for
FP16 at $B=23$, FP8 at $47$ and \ourmethod{} at $88$, and the whole step
$1.07$, $0.61$ and $0.41$\,ms. The write-side page quantization adds
$0.04$\,ms per request to the step and takes $5.2\%$ of the GPU time
window for a 16K prefill.

\subsection{Model Quality}
\label{sec:eval:accuracy}

Table~\ref{tab:accuracy} reports quality on Qwen3-8B and Qwen3-32B. Within
each model the rows share prompts and scoring rules; the FP8 row is
FlashAttention-3's full-FP8 path, which holds Q, K, V and the probabilities
in E4M3. On GSM8K, MATH-500, GPQA Diamond and HumanEval
it is within 2.2 points of BF16 KV at both scales, where FP8 KV is also
within about 2.2. LongBench stays within 0.48 points and perplexity within
0.030 and 0.076.
Among the three 4-bit caches on Qwen3-8B none is uniformly ahead:
TurboQuant is 2.28 points below BF16 KV on GSM8K and 0.26 above it in
perplexity, and SAW-INT4 is 3.05 points below on HumanEval, while the FP4
pages of \ourmethod{} store 4.0 bits per element against TurboQuant's
4.19.

On MMLU-Pro \ourmethod{} is 1.13 and 0.52 points below BF16 KV,
between TurboQuant's 0.59 and SAW-INT4's 1.52 on Qwen3-8B. On the
RULER mean it is 1.29 and 1.15 points lower. Three subsets account for
most of the gap on Qwen3-8B, and one accounts for about three quarters
on Qwen3-32B.

On AIME25, \ourmethod{} scores 61.88 on Qwen3-8B and 68.75 on Qwen3-32B,
compared with 61.67 and 71.46 for BF16 KV.

\section{Related Work}
\label{sec:related-work}

\paragraph{KV-cache quantization.}
Prior work improves low-bit KV fidelity through per-channel Keys (KIVI, KVQuant) \citep{liu2024kivi,hooper2024kvquant}, residual compensation (GEAR) \citep{kang2024gear}, rotations and vector quantization (QuaRot, TurboQuant) \citep{ashkboos2024quarot,zandieh2025turboquant}, and adaptive channel precision that mixes bit widths or formats in one cache (ChanMix, Kitty) \citep{liao2026chanmix,xia2025kitty}, at the cost of heterogeneous scales and formats inside the attention kernel.
\ourmethod{} keeps uniform symmetric FP4 blocks and adapts smoothing and centering from weight and activation quantization \citep{xiao2023smoothquant,lin2024awq}, QServe's SmoothAttention and SageAttention's Key centering \citep{lin2025qserve,zhang2025sageattention}: its fixed post-RoPE Key centering and reciprocal Query--Key scaling are calibrated against attention-output error without updating cached Keys.

\paragraph{Low-bit attention and serving.}
SageAttention \citep{zhang2025sageattention,zhang2025sageattention2,zhang2025sageattention3} and ScaleSearch \citep{gupta2026scalesearch} quantize 16-bit KV on the fly within each attention call, and FlashAttention-3 \citep{shah2024flashattention3} computes on FP8 KV; none keeps a compressed cache.
Kernels over a persistent 4-bit cache instead convert stored codes at every step: QServe computes on FP16 CUDA cores \citep{lin2025qserve}, BitDecoding reconstructs INT4 KV into FP16 operands for Hopper WGMMA \citep{du2026bitdecoding}, TurboAttention reconstructs INT4/INT2 KV into INT8 operands \citep{kang2025turboattention}, and vLLM's implementation of TurboQuant \citep{zandieh2025turboquant} looks up every code on CUDA cores, rebuilds the history in FP16 for appends of more than 128 tokens, and keeps the first and last two layers in BF16.
\ourmethod{} widens E2M1 codes into E4M3 operands and folds the scales into score processing and accumulation, so no reconstruction precedes the MMA, and unlike designs that rely on the FP4 matrix support of Blackwell and CDNA4, including TensorRT-LLM's NVFP4 KV cache \citep{zhang2025sageattention3,du2026bitdecoding,chakrabarti2026ultraquant,nvidia2025nvfp4kv}, it needs only FP8 matrix units.
Among serving engines, vLLM and SGLang \citep{kwon2023pagedattention,zheng2024sglang} offer FP8 KV caches \citep{vllm2026quantizedkv}; Kitty pages mixed-precision KV \citep{xia2025kitty}, and SAW-INT4 writes INT4 KV in SGLang but reconstructs it into a high-precision workspace for append \citep{jia2026sawint4}.
\ourmethod{} consumes the FP4 history directly for both decode and cached-prefix append in a paged engine.

\section{Conclusion}
\label{sec:conclusion}

We presented \ourmethod{}, a representation--kernel--runtime co-design that runs FP8 attention directly over a persistent FP4 KV cache.
Its FP4 codes widen exactly into FP8 Tensor Core operands and its scales are applied where the two matrix products admit them, so attention never reconstructs high-precision KV tiles. Offline-calibrated Key centering and Query--Key scaling keep this block format accurate, and one paged cache serves both decode and append without scheduler changes.
In the H100 decode sweeps, the kernel is up to $3.10\times$ as fast as FP16 and $1.69\times$ as fast as FP8 FlashAttention-3, and $1.15$--$2.02\times$ as fast as the fastest prior four-bit kernel.
In vLLM across five models, the FP4 cache serves $1.64$--$1.91\times$ the concurrent requests of FP8 KV and achieves $1.25$--$1.77\times$ its decode-step rate at each method's memory-limited concurrency, with quality close to BF16 KV.
Our H100/vLLM design needs only FP8 matrix units and page-granular scales, suggesting applicability to other paged engines and FP8-capable GPUs.

\bibliography{main}
\bibliographystyle{mlsys27/mlsys2025}

\end{document}